\documentclass[a4paper,UKenglish]{lipics-v2021}

\usepackage{amsmath,amssymb}
\usepackage{graphicx}
\usepackage{tikz}
\usepackage[normalem]{ulem}
\usepackage{subcaption}
\usepackage{algorithm}
\usepackage{algpseudocode}

\renewcommand{\P}{\mathcal{P}}

\newcommand{\seg}[1]{\overline{#1}}
\newcommand{\VP}{\mathrm{VP}}
\newcommand{\WVP}{\mathrm{WVP}}

\newcommand{\OD}{\mathrm{OD}}
\newcommand{\ID}{\mathrm{ID}}
\newcommand{\ROD}{\mathrm{OD}_{R}}
\newcommand{\RID}{\mathrm{ID}_{R}}
\newcommand{\DR}{\mathrm{DR}}
\newcommand{\RDR}{\mathrm{DR}_{R}}
\newcommand{\LBV}{\mathit{LBV}}
\newcommand{\RBV}{\mathit{RBV}}

\newcommand{\OPT}{\mathrm{OPT}}

\newtheorem{assumption}{Assumption}

\title{Optimal Segment-to-Segment Guarding in Simple Polygons}


\author{Arash Vaezi}
{School of Computer Science, The Institute for Research
in Fundamental Sciences (IPM)}
{avaezi@sharif.edu}
{}{}

\author{Alireza Zarei}
{Department of Mathematical Sciences, Sharif University
of Technology}
{zarei@sharif.edu}
{}{}

\nolinenumbers
\authorrunning{A. Vaezi and A. Zarei}

\Copyright{Arash Vaezi and Alireza Zarei}

\DOIPrefix{}
\makeatletter
\def\subjclassHeading{}
\def\@ccsdescString{\par\vskip-\topmattervskip\baselineskip}
\makeatother

\hideLIPIcs
\makeatletter
\def\subjclassHeading{}
\def\@ccsdescString{\par\vskip-\topmattervskip\baselineskip}
\makeatother

\begin{document}
\maketitle

\begin{abstract}
Visibility is inherently continuous and may not admit finite discretization.
The bounded diameter ratio $(\DR)$ captures the width imbalance of a simple polygon $(\P)$ with respect to the visibility of a segment. We show that polynomially bounded diameter ratio is a structural condition that guarantees finite polynomial-size discretizations for segment visibility. This ratio governs the worst-case discretizability of segment-to-segment visibility.
Under the condition that $\DR = \mathrm{poly}(n)$, where $n$ is the complexity of $\P$, we can select a finite and optimal set of guards on one segment to cover the other. We provide matching lower bounds, showing that this condition is sometimes necessary to guarantee a finite polynomial-size output set.
\end{abstract}

\clearpage          
\setcounter{page}{1} 

\section{Introduction}
\label{sec:introduction}
Visibility in a simple polygon $\P$ is continuous. Let $\P$ be a simple polygon, and let $\mathrm{int}(\P)$ denote its interior. Two points $x$ and $y$ in $\P$ are visible to each other
if and only if $\seg{xy}$ lies in $\P$. In particular, touching the boundary of $\P$ without
entering its exterior does not obstruct visibility. The visibility polygon of a point $q \in \P$, denoted by $\VP(q)$, is the set of all points in $\P$ visible to $q$. A vertex of $\P$ is called \textit{reflex} if its interior angle exceeds $180^\circ$; reflex vertices are the primary sources of visibility obstructions. 
Bonnet and Miltzow~\cite{BonnetMiltzow2020} showed that no fixed finite point set can represent all visibility behaviors of a viewer. A discretization therefore needs a structural assumption on $\P$.
We consider discretization of visibility between two given segments in $\P$. Let $\seg{xy}$ and $\seg{uv}$ be segments in $\P$ such that the target $\seg{uv}$ is weakly visible\footnote{Every point of the source segment is visible to at least one point of the target segment, and every point of the target segment is visible to at least one point of the source segment.  Since segments can be split, without loss of generality, we assume no subset of the target or the source is invisible to the other one. } from the source $\seg{xy}$. We seek a finite set $\mathcal{S}\subseteq\seg{xy}$ with
$\seg{uv}\subseteq\bigcup_{s\in\mathcal{S}}\VP(s)$. 
 Our assumption is called the \textit{bounded diameter ratio} denoted by $\DR$. We will define this assumption formally later. 

To see why discretization of visibility is important, let's first see an example. In the art gallery problem we seek a minimum-cardinality set $G\subseteq\P$ with $\P=\bigcup_{g\in G}\VP(g)$. Guards restricted to the vertices of $\P$ give a finite set system, whereas point guards, which may lie anywhere in $\P$ (or on the boundary of $\P$), give a continuous search space. The problem is hard in several senses. O'Rourke and Supowit~\cite{cite:rou&sup} proved hardness for polygons with holes, Lee and Lin~\cite{lee} proved NP-hardness of vertex guarding in simple polygons, and Aggarwal~\cite{cite:aggarval} extended this to point guarding. Eidenbenz, Stamm and Widmayer~\cite{cite:Eidenbenz} proved APX-hardness for simple polygons, and for polygons with holes they obtained logarithmic inapproximability~\cite{cite:Eidenbenz2}, in line with the hardness of Set Cover~\cite{cite:Feige,cite:Raz&Safra}. Abrahamsen, Adamaszek and Miltzow~\cite{cite:stoc} showed that the problem is $\exists\mathbb{R}$-complete.
Efrat and Har-Peled~\cite{16} give guarantees relative to a dense grid of candidates, and Bonnet and Miltzow~\cite{cite:EdouardTilmann} give an $O(\log|\OPT|)$-approximation under integer coordinates and general position of vertices assumptions, where $|\OPT|$ indicates the size of an optimal solution.

Bonnet and Miltzow showed that in general there are polygons in which, for every finite candidate set, some viewer sees a point that no candidate within distance one of it sees~\cite[Lemma~4]{BonnetMiltzow2020}, and for every constant $c$ polygons in which no $c-1$ candidates cover the visibility region of every viewer~\cite[Lemma~5]{BonnetMiltzow2020}. Point guarding therefore cannot be discretized without an additional structural assumption on $\P$; they use integer coordinates and general position as mentioned. 

\textbf{Our Contributions.}
Let $\seg{xy}$ (the \textit{source}) and $\seg{uv}$ (the \textit{target}) be segments given in $int(\P$) or on the boundary of $\P$.
\begin{itemize}
\item \textit{Discretization.} If $\DR=\mathrm{poly}(n)$, we compute a set $\mathcal{S}\subseteq\seg{xy}$ of size $\mathcal{O}(\DR)$ whose visibility polygons cover $\seg{uv}$ (Theorem~\ref{thm:finite-S})\footnote{An earlier approach to segment-to-segment guarding appeared in~\cite{ictcs}; this paper revises and substantially extends it.}.

\item \textit{Optimality.} We show that the proposed algorithm's output yields a minimum-cardinality guard set (Theorem~\ref{thm:minimality}).

\item \textit{Lower bound.} There are polygons in which every guard set on the source segment has size $\Omega(\DR)$ (Theorem~\ref{thm:necessity-ar}), so the dependence on $\DR$ is unavoidable in the worst case.
\end{itemize}

\textit{Organization.}
Section~\ref{sec:contribution} considers discretizing segment to segment visibility; Section~\ref{sec:optimality} deals with the optimality of the algorithm mentioned in Section~\ref{sec:contribution}. Section~\ref{sec:necce} provides a lower bound on that result. Finally, Section~\ref{sec:conclusion} includes some conclusions.

\section{Inter-segment visibility}
\label{sec:contribution}
To guarantee that a finite set of guards on the source segment $\seg{xy}$ can cover the target segment $\seg{uv}$, some geometric restriction on the polygon is necessary. We introduce such a restriction via a \textit{bounded diameter ratio}. Since our setting always involves a specific source--target pair, it is natural to define this ratio relative to the relevant reflex vertices---those that can actually obstruct visibility between the two segments. 
For each point on the source, there could be at most two reflex vertices that obstruct the point's view of the target. When a point $q \in \seg{xy}$ does not see the full target, its visibility can be blocked from the left and/or from the right by reflex vertices of $\P$. 
The intersection of $\seg{uv}$ and $\VP(q)$, whenever nonempty, is a closed interval (from Lemma~\ref{lem:connected-segment-visibility}). Denote the visible interval of $\seg{uv}$ for $q$ by $I(q)$. 
As we show in Observation~\ref{obs:lbvrbvunique}, corresponding to $q$, at most two such vertices can simultaneously block visibility to the target: one defining the left endpoint of $I(q)$ and one defining the right endpoint. These blocking reflex vertices may change if we change $q$ and move along the source. Their precise definitions and computation are given in Definition~\ref{def:lbv-rbv}.

\begin{definition}
\label{def:lbv-rbv}
For a point $q$ on the source, imagine standing at $q$, while $x$ lies to the left and $y$ lies to the right of $q$. There exists a unique reflex vertex $\LBV_{q}$ (if it exists) (Observation~\ref{obs:lbvrbvunique}) such that the segment $\seg{q\LBV_{q}}$ lies entirely inside (or on the boundary) of $\P$, and the ray originating at $q$ and passing through $\LBV_q$ intersects $\seg{uv}$ and passes through at least one reflex vertex, and has the exterior of $\P$ on the left side of $\seg{q\LBV_{q}}$ around $\LBV_{q}$. The order of points on this ray is $q$, $\LBV_q$, and the intersection point on the target. The entire segment from $q$ to this intersection point lies inside (or on the boundary) of $\P$. If multiple reflex vertices lie on this ray between $q$ and the intersection point on $\seg{uv}$, the closest reflex vertex to $q$ along that ray defines $\LBV_{q}$. The same strategy defines $\RBV_{q}$, except that the exterior of $\P$ lies on the right side of $\seg{q\RBV_{q}}$ around $\RBV_q$.
\end{definition}

We use the term blocking vertex only for a vertex that
determines a limit of visibility on the target. In particular,
if $q$ sees the entire target, neither side is blocked.

Note that a blocking reflex vertex determines an
endpoint of the visible interval, while we consider the endpoint
itself visible.
Let's consider another definition. For a simple polygon $\P$, the diameter of $\P$ is the maximum distance between two parallel supporting lines that touch convex vertices of $\P$ from the outside, without intersecting its interior. In the following, we define another inner-diameter for $\P$, so for better presentation, we call the diameter of $\P$ as the \textit{outer-diameter}.

\begin{definition}[Inner-diameter]
\label{def:InnerD}
Let $\P$ be a given simple polygon containing a given source segment $\seg{xy}$ and a given target segment $\seg{uv}$.
For a point $p\in\seg{xy}$, 
consider $\LBV_p$, $\RBV_p$, and two distinct parallel lines $\ell_1$ and $\ell_2$
passing through $\LBV_p$ and $\RBV_p$, respectively. Such a pair
of lines is \emph{admissible} if the following conditions hold.
\begin{itemize}
    \item The line $\ell_1$ contains no edge of $\P$ incident
to $\LBV_p$, and $\ell_2$ contains no edge of $\P$
incident to $\RBV_p$.
\item With respect to a common orientation of the two
parallel lines, the exterior of $\P$ lies locally at
$\LBV_p$ strictly to the left of $\ell_1$ and locally at
$\RBV_p$ strictly to the right of $\ell_2$, while $\RBV_p$
lies strictly to the right of $\ell_1$ and $\LBV_p$
lies strictly to the left of $\ell_2$.
    \item The segment $\seg{\LBV_p\RBV_p}$ lies completely inside or on the boundary of $\P$.
\end{itemize}

Let $\ID_p$ be the greatest lower bound on the
perpendicular distances between all admissible pairs
of parallel lines. If no such pair exists, we set
$\ID_p=0$.

Let $X$ be the set of points of $\seg{xy}$ whose visible
intervals are bounded on both sides by distinct blocking
reflex vertices. When $X\ne\emptyset$, the restricted
inner-diameter is defined as
$
\RID=\min_{p\in X}\ID_p.
$

This minimum exists because $\ID_p$ depends only on the
ordered pair of blocking vertices, and there are finitely
many such pairs. \qed
\end{definition}

\begin{figure}[htp]
\begin{center}
\includegraphics[scale=0.5]{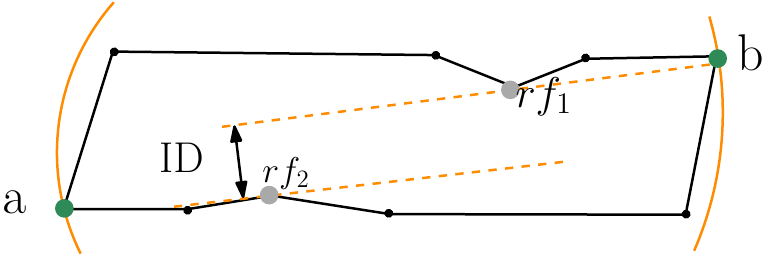}
\caption{$\ID$ indicates the inner-diameter, and the distance between $a$ and $b$ is the outer-diameter of the polygon illustrated in this figure.}
\label{fig:id}
\end{center}
\end{figure}

See Figure~\ref{fig:id} for an example of Definition~\ref{def:InnerD}.

For the given source and target segments, let $\ROD$
denote the larger of the Euclidean diameters of
$\WVP(\seg{xy})$ and $\WVP(\seg{uv})$, where
$\WVP(e)$ consists of all points of $\P$ visible from
at least one point of $e$. In particular,
$|\seg{uv}|\leq\ROD$.

\textit{Diameter ratio.}
Whenever $\RID$ is defined and strictly positive,
the restricted diameter ratio of $\P$ with respect to
the given source and target segments is defined as
$$
\RDR(\P)=\frac{\ROD}{\RID}.
$$

\begin{assumption}[Bounded Diameter Ratio]
\label{assumme:AR}
Let $\P$ be a simple polygon with $n$ vertices containing
a source segment $\seg{xy}$ and a target segment $\seg{uv}$.
We assume that the restricted inner-diameter $\RID$ is
well-defined and strictly positive, and that the restricted
diameter ratio is polynomially bounded in $n$. That is,
$$
\RID>0
\qquad\text{and}\qquad
\RDR(\P)=\frac{\ROD}{\RID}=\operatorname{poly}(n).
$$
\end{assumption}

For the remainder of the paper, we write $\OD$, $\ID$,
and $\DR(\P)$ for $\ROD$, $\RID$, and $\RDR(\P)$,
respectively.

\textit{Computability.}
The slicing algorithm uses visibility queries and does
not require the numerical values of $\OD$ or $\ID$.
These parameters are used to bound the number of guards
and the running time.

However, we already know that
the outer-diameter $\OD$ can be computed in
$\mathcal{O}(n)$ time by first constructing the
convex hull of the simple polygon using the
algorithm of McCallum and Avis~\cite{mccallum1979}
and then applying the rotating-calipers technique
of Toussaint~\cite{toussaint1983}, provided that
$\OD$ denotes the standard Euclidean diameter.
To compute the inner-diameter $\ID$, we examine
the $\mathcal{O}(n^2)$ pairs of reflex vertices
and determine the minimum admissible separation
between their supporting lines.

\textbf{A lower bound on the length of visible intervals.}
We now establish the geometric relationship between the
inner-diameter of $\P$ and the length of a visible interval
on the target segment. This relationship plays a central
role in bounding the number of points required to cover
the target segment.

\begin{observation}
\label{obs:I-larger-ID}
Consider a simple polygon $\P$ satisfying
Assumption~\ref{assumme:AR}. Let $p\in\seg{xy}$ be a point
whose visible interval $I_p$ on the target segment $\seg{uv}$
is bounded on both sides by two distinct blocking reflex
vertices $\LBV_p$ and $\RBV_p$. Then,
$
|I_p|>\RID.
$
\end{observation}

\begin{proof}
Let $a$ and $b$ be the endpoints of $I_p$ determined by
$\LBV_p$ and $\RBV_p$, respectively.

By Assumption~\ref{assumme:AR}, we have $\RID>0$.
Consequently, there exists at least one admissible pair
of parallel lines through $\LBV_{p}$ and $\RBV_{p}$, since otherwise
$\ID_p=0$ by Definition~\ref{def:InnerD}, contradicting
$\RID>0$.
Recall that $\RID\leq\ID_p$, so it suffices to
show that there exists an admissible pair, or a limit
of admissible pairs, whose distance is strictly smaller
than $|I_p|$.

Let $\ell_1$ and $\ell_2$ be an arbitrary admissible pair
of parallel lines passing through $\LBV_{p}$ and $\RBV_{p}$,
respectively. We distinguish two cases.

\textit{Case 1.} The point $p$ lies between $\ell_1$ and
$\ell_2$, or on either of them
(see Figure~\ref{fig:obs11-case1}).

\begin{figure}[htbp]
    \centering
    \includegraphics[width=\linewidth]{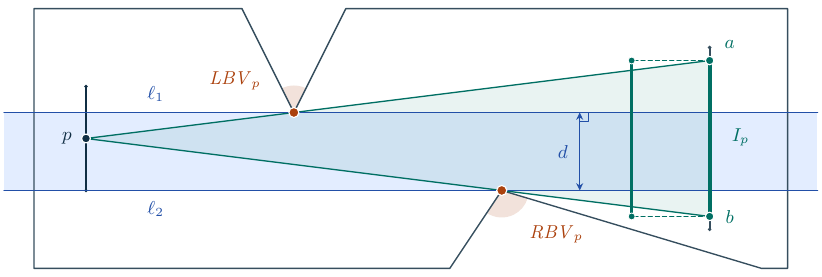}
    \caption{Case~1 of Observation~\ref{obs:I-larger-ID}.
    The point $p$ lies inside the strip bounded by
    $\ell_1$ and $\ell_2$. The orthogonal projection of
    $\seg{ab}$ onto the common normal of the two parallel
    lines extends beyond both boundaries of the strip.
    Hence, $|I_p|>d(\ell_1,\ell_2)$.}
    \label{fig:obs11-case1}
\end{figure}

Since $\LBV_{p}$ and $\RBV_{p}$ lie strictly between $p$ and their
corresponding target endpoints, $a$ and $b$ lie on or
beyond opposite boundaries of the strip bounded by
$\ell_1$ and $\ell_2$. At least one of them lies strictly
beyond its corresponding boundary. Hence, the orthogonal
projection of $\seg{ab}$ onto the common normal of
$\ell_1$ and $\ell_2$ is strictly longer than the distance
between these lines. Consequently,
$
|I_p|=|\seg{ab}|>d(\ell_1,\ell_2)\geq\ID_p\geq\RID.
$

\textit{Case 2.} The point $p$ lies outside the strip
bounded by $\ell_1$ and $\ell_2$.

The points $p,\LBV_p,\RBV_p$ cannot be collinear in
this case. Indeed, otherwise both blockers would lie on
the same ray from $p$, since $p$ lies outside the strip.

Orient this ray from $p$ towards the blockers. The local
exteriors of $\P$ at $\LBV_p$ and $\RBV_p$ lie on the
left and right, respectively.

Take a common normal pointing from $\ell_1$ towards
$\ell_2$ and interpolate it linearly towards the right
normal of the ray. Before the final position, its scalar
product with the vector from $\LBV_p$ to $\RBV_p$
remains positive. The exterior-side inequalities remain
strict, since they are strict initially and weak at the
limit. Avoiding the finitely many edge directions gives
admissible pairs with separation tending to zero.
This contradicts $\ID_p\geq\RID>0$.

Without loss of generality, assume that $\ell_1$ separates
$p$ from $\ell_2$.

Consider the line passing through $p$
parallel to $\seg{\LBV_p\RBV_p}$, and let $q_1$ and $q_2$
be its intersections with $\ell_1$ and $\ell_2$, respectively.
The points appear in the order $p,q_1,q_2$, and the
quadrilateral $\LBV_p\RBV_p q_2q_1$ is a parallelogram.

Translate $\seg{q_1q_2}$ along its supporting line towards
$p$ until $q_1$ coincides with $p$. During this translation,
the lines through $\LBV_p,q_1$ and $\RBV_p,q_2$ rotate
about $\LBV_p$ and $\RBV_p$, respectively, while remaining
parallel since the parallelogram is preserved. Denote the
resulting parallel lines by $\ell'_1$ and $\ell'_2$,
as illustrated in Figure~\ref{fig:obs11-case2}.

\begin{figure}[htbp]
    \centering
    \includegraphics[width=\linewidth]{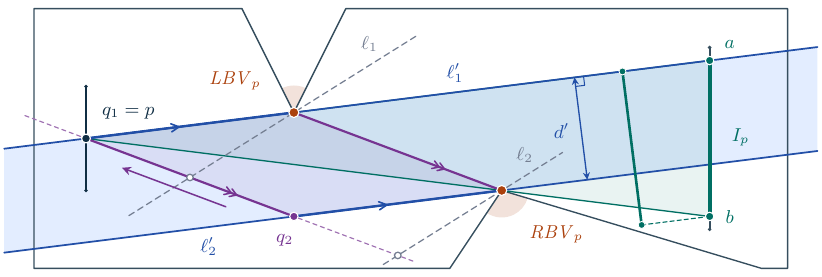}
    \caption{Case~2 of Observation~\ref{obs:I-larger-ID}.
    Initially, $p$ lies outside the strip bounded by the
    dashed lines $\ell_1$ and $\ell_2$. The hollow circles
    indicate the initial positions of $q_1$ and $q_2$.
    Translating $\seg{q_1q_2}$ towards $p$ preserves the
    parallelogram $\LBV_p\RBV_p q_2q_1$. When $q_1$
    coincides with $p$, the resulting parallel lines
    $\ell'_1$ and $\ell'_2$ bound a strip containing $p$
    on its boundary. Consequently,
    $|I_p|>d(\ell'_1,\ell'_2)$.}
    \label{fig:obs11-case2}
\end{figure}

We first show that the local exterior-side condition is
preserved throughout this translation. Since every interior
point of $\seg{ab}$ is visible from $p$, we have
$\triangle pab\subseteq\P$. Consequently, the local exterior
of $\P$ at $\LBV_p$ lies on the side of the supporting line
of $\seg{p\LBV_p}$ opposite to $\RBV_p$, and the local
exterior at $\RBV_p$ lies on the side of the supporting
line of $\seg{p\RBV_p}$ opposite to $\LBV_p$.
These conditions hold at least non-strictly, since an
incident edge may lie on either supporting line.

Throughout the translation, $\ell_1$ rotates towards the
supporting line of $\seg{p\LBV_p}$ until it coincides
with it. Similarly, $\ell_2$ rotates towards the
supporting line of $\seg{p\RBV_p}$ without reaching it,
since $q_2$ remains at a distance of at least
$|\seg{\LBV_p\RBV_p}|>0$ from $p$.

Since the initial pair is admissible, the local exterior
at $\LBV_p$ lies strictly on the side of $\ell_1$
opposite to $\RBV_p$, and the local exterior at $\RBV_p$
lies strictly on the side of $\ell_2$ opposite to $\LBV_p$.
As neither rotating line passes its corresponding
supporting line, both local exteriors remain strictly
on their required sides throughout the rotation,
except possibly at the final position of $\ell_1$.

Since $\P$ has finitely many edges, only finitely many
orientations can violate the first condition of
Definition~\ref{def:InnerD}. Therefore, $\ell'_1$ and
$\ell'_2$ form an admissible pair or can be approached
arbitrarily closely by admissible pairs. By continuity
of the distance between parallel lines, we have
$
d(\ell'_1,\ell'_2)\geq\ID_p.
$

Finally, since $p$ lies on $\ell'_1$, the argument of
Case~1 applies to the resulting pair of parallel lines.
Consequently,
$
|I_p|=|\seg{ab}|>d(\ell'_1,\ell'_2)
\geq\ID_p\geq\RID.
$
This completes the proof.
\end{proof}

For segment guarding, we obtain Theorem~\ref{thm:finite-S}.

\begin{theorem}
\label{thm:finite-S}
Let $\P$ be a simple polygon satisfying the bounded diameter ratio (Assumption~\ref{assumme:AR}). Then, there exists a finite set $\mathcal{S} \subseteq \seg{xy}$ such that
$|\mathcal S| \le c \cdot \DR(\P)$
for a small constant $c$, and
$\seg{uv} \subseteq \bigcup_{s \in \mathcal S} \VP(s)$.
\end{theorem}

\textit{Proof.} We already know that $\DR(\P) = \OD/\ID$, for the proof of Theorem~\ref{thm:finite-S}, we present an algorithm denoted as the slicing algorithm (Section~\ref{subsec:slicing-algorithm}) that decomposes $\overline{uv}$ into visibility intervals. Lemma~\ref{lem:covering-target} and Lemma~\ref{lem:j-iteration} prove that the points in $\mathcal{S}$ cover the target. Observation~\ref{obs:I-larger-ID} establishes that each interval has length $\geq \ID$. Since $\overline{uv}$ has maximum length $\OD$, the number of intervals is $\leq \frac{\OD}{\ID} +c = \mathcal{O}(\DR)$, where $c \geq 0$ is a small constant. Thus, we conclude $|\mathcal{S}|$ is finite and bounded by $\DR$. By Lemma~\ref{lem:finite-poly} and Corollary~\ref{cor:progress}, $|\mathcal S|\le \lceil \OD/\ID\rceil+4 \le c\cdot\DR(\P)$.

\subsection{Segment slicing algorithm}
\label{subsec:slicing-algorithm}
The slicing algorithm incrementally partitions the source segment $\seg{xy}$ into a sequence of points whose union of visibility polygons covers the entire target segment $\seg{uv}$. Assume (without loss of generality) that $\seg{uv}$ is weakly visible from $\seg{xy}$. Also, consider the labels of both segments so that if we stand on $\seg{xy}$ with $x$ on our left and $y$ on our right, then $u$ lies on the left and $v$ on the right.

For each point on the source, the algorithm begins by identifying $\LBV$ and $\RBV$ vertices of that point. 
Note that by Definition~\ref{def:lbv-rbv}, $\LBV$ and $\RBV$ are defined with respect to a given source and target segment. During the algorithm, these roles may be exchanged (e.g., when computing $\LBV_v$, we treat $\seg{uv}$ as the source and $\seg{xy}$ as the target). The subscript $q$ always indicates the point on the segment currently serving as the source.

\textbf{Computing $\LBV_{q}$ and $\RBV_{q}$ for a point $q$ on $\seg{xy}$}.
We already know that $\seg{xy}$ and $\seg{uv}$ are weakly visible, so $q$ is visible to at least one point on $\seg{uv}$. Consider the line $\seg{qu}$ and run a sweeping algorithm on the reflex vertices of $\P$ to obtain a line that meets the requirements of Definition~\ref{def:lbv-rbv}. That is a line that lies on at least one reflex vertex passing $\seg{uv}$ and holds other reflex vertices of $\P$ on its left side. Note that if multiple reflex vertices lie on this line, the closest reflex vertex to $q$ along that line defines $\LBV_{q}$. Using the same sweeping algorithm on the other side with an opposite direction obtains $\RBV_{q}$.

\subsubsection{Computing points on $\seg{xy}$}
\label{alg:main}
We assume $\seg{xy}$ and $\seg{uv}$ are weakly visible, so $x$ and $y$ each see at least one point on $\seg{uv}$.
($\bigstar$) Set $x_{0}$ to be the intersection of line passing from $\seg{v\LBV_{v}}$ with $\seg{xy}$, and set $y_{0}$ to be the intersection of line passing from $\seg{ u\RBV_{u}}$ with $\seg{xy}$ (note that to compute $\LBV_{v}$ and/or $\RBV_{u}$ we have to consider $\seg{uv}$ as the source and $\seg{xy}$ as the target). For now, without loss of generality, assume $x_0 = x$ and $y_0 = y$.

The algorithm computes sequences $x_i$ and $y_i$ on $\seg{xy}$ until reaching an iteration $j \ge 1$ where $x_j$ lies to the right of (or on) $y_j$. Under the bounded diameter ratio assumption, the number of iterations is polynomial (Lemma~\ref{lem:finite-poly}), and the output set $\mathcal{S}= \{x_i, y_i \mid 0 \le i \le j\}$ covers the target (Lemma~\ref{lem:covering-target}).

\textit{Iterations.}
For $i \ge 0$, let $t_{x_i}$ be the intersection of the line through $x_i$ and $\LBV_{x_i}$ with $\seg{uv}$, and let $t_{y_i}$ be the intersection of the line through $y_i$ and $\RBV_{y_i}$ with $\seg{uv}$.

The algorithm also stops as soon as the covered parts of $\seg{uv}$ meet.

Consider $t_{x_{i}}$ and $t_{y_{i}}$ as middle points on $\seg{uv}$ where $\P$ lies on the left side of $\LBV_{t_{x_{i}}}$ and to the right side of $\RBV_{t_{y_{i}}}$. Compute $\LBV_{t_{x_i}}$ and $\RBV_{t_{y_i}}$. Then, compute:
\begin{itemize}
\item $x_{i+1}$ is the intersection of $\seg{xy}$ with the line through $t_{x_i}$ and $\LBV_{t_{x_i}}$;
\item $y_{i+1}$ is the intersection of $\seg{xy}$ with the line through $t_{y_i}$ and $\RBV_{t_{y_i}}$.
\end{itemize}

If $x_{i+1}$ lies to the left of $y_{i+1}$, set $i=i+1$ and repeat the iteration procedure. Otherwise (that $x_{i+1}$ lies to the right of $y_{i+1}$ (or if they lie on one point)), we reach the $j^{th}$ iteration and the slicing algorithm stops (Lemma~\ref{lem:j-iteration} shows that in the $j^{th}$ iteration the target gets covered successfully).

\begin{figure}[htp]
\begin{center}
\includegraphics[scale=0.44]{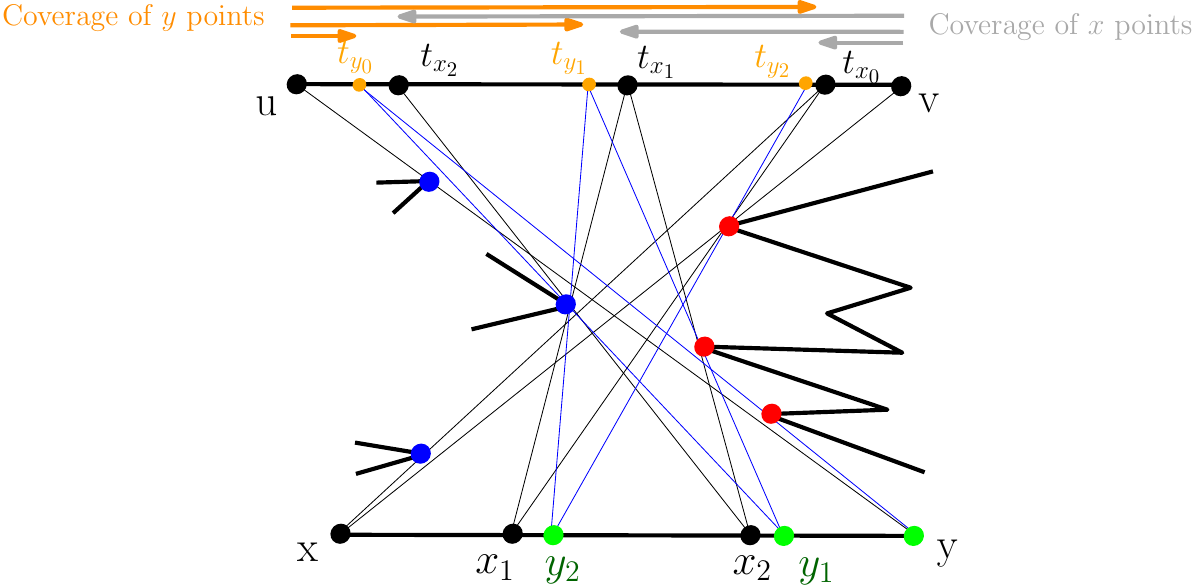}
\caption{In the second iteration $(j=2)$, the slicing algorithm concludes, having successfully covered the entire target segment.}
\label{fig:j-iteration-coverage1}
\end{center}
\end{figure}

\textit{Remark.} In case one of the points $\LBV$, $\RBV$ does not exist, the corresponding lines also do not exist. If it is an $x$ or $y$ point, then that point in that iteration can see the rest of the target. If it is a $t$ point, it can see the rest of the source, so the next point on the source is $x$ or $y$ itself. Thus, the algorithm has already reached a position where the points can see the entire target, and the slicing algorithm terminates.

Figure~\ref{fig:j-iteration-coverage1} provides an example that illustrates the iterative process of the slicing algorithm.

The set $\mathcal{S}$ consists of all $x_i$ and $y_i$ points produced by the algorithm.

\textit{Complexity and correctness.}
The slicing algorithm stores the polygon vertices, preprocessed reflex vertices, and a constant amount of information per iteration, requiring $\mathcal{O}(n)$ space. The total time becomes polynomial when $\DR(\P)$ is polynomial in $n$.

\section{Optimality of the slicing algorithm}
\label{sec:optimality}
In this section, our aim is to show that from the output of the slicing algorithm, we can obtain a \textit{minimum-cardinality} set of source points whose visibility intervals cover the entire target segment $\seg{uv}$. We first establish an upper bound on the size of this algorithm's output.

\begin{corollary}
\label{cor:progress}
Considering $\mathcal{S}$ as the output set of the slicing algorithm, we have the upper bound
$|\mathcal S| \;\le\; \lceil \frac{\OD}{\ID} \rceil + 4 \;=\; c \cdot \DR$, for a small constant $c$.
\end{corollary}

\begin{proof}
We decompose the contributions to $|\mathcal S|$ into three categories: interior steps, endpoint steps, and the terminal meeting points.

\noindent\textbf{Interior steps.}
By the construction of the slicing algorithm, consecutive
visibility intervals generated by each sequence share
only their common endpoint, as established in
Lemma~\ref{lem:finite-poly}. Therefore, by
Observation~\ref{obs:I-larger-ID}, each nonterminal
interior step increases the covered length of $\seg{uv}$
by at least $\ID$.
Let $\delta_L, \delta_R \in [0, \ID)$ denote the (possibly zero) clipped portions near $u$ and $v$, respectively, that are covered by steps whose intersection with the target occurs at an endpoint rather than in the interior. The total interior length of $\seg{uv}$ is therefore
$\OD_{\mathrm{int}} = \OD - \delta_L - \delta_R$.

Since each interior step contributes at least $\ID$ of new coverage in this interior region, the number of such steps is bounded by
$
N_{\mathrm{int}} \;\le\; \left\lceil \frac{\OD_{\mathrm{int}}}{\ID} \right\rceil = \left\lceil \frac{\OD - \delta_L - \delta_R}{\ID} \right\rceil$.

\noindent\textbf{Endpoint steps.}
The clipped parts $\delta_L$ and $\delta_R$ themselves may require up to one special step each: Near $u$, a first step whose visible interval starts at $u$ and extends less than $\ID$ into the interior. Near $v$, a last step whose visible interval ends at $v$ and extends less than $\ID$ into the interior. In the worst case, both are needed, so we may consider up to $N_{\mathrm{end}} \;\le\; 2$ extra points due purely to endpoint clipping.

\noindent\textbf{Meeting of the two fronts.}
The algorithm maintains a left front and a right front. It terminates in iteration $j$ when the points $x_j$ and $y_j$ meet, i.e., when $x_j$ lies to the right of $y_j$ or they coincide. At this terminal iteration, it is possible that both $x_j$ and $y_j$ are added to $\mathcal{S}$, even though only one of them may actually be needed to complete coverage of $\seg{uv}$. In particular:
\begin{itemize}
\item If $x_j \neq y_j$, they may correspond to two distinct points, and the worst case is that \textit{both} of them are not necessary, so we can view them as ``extra'' points.
\item If $x_j = y_j$ (the two fronts meet exactly at one point), that point might still be redundant globally (i.e., the union of intervals from earlier points already covers $\seg{uv}$), so we may again have at most one ``extra'' point.
\end{itemize}
Thus, the terminal meeting contributes at most $N_{\mathrm{meet}} \le 2$ additional points. For safety, and to keep the bound simple, we will account for this with a constant additive term; in the global bound below we use a margin of $+2$ to cover this and any overlap with the endpoint steps.

\noindent\textbf{Putting everything together.}
Combining the three contributions gives
$
|\mathcal S| \;\le\; N_{\mathrm{int}} + N_{\mathrm{end}} + N_{\mathrm{meet}} \;\le\; \left\lceil \frac{\OD - \delta_L - \delta_R}{\ID} \right\rceil + 4$.
Since $\delta_L, \delta_R \ge 0$, we have
$\left\lceil \frac{\OD - \delta_L - \delta_R}{\ID} \right\rceil \le \left\lceil \frac{\OD}{\ID} \right\rceil$,
and therefore
$|\mathcal S| \le \left\lceil \frac{\OD}{\ID} \right\rceil + 4 = c \cdot \DR$,
where $c$ is a small constant. This completes the proof.
\end{proof}

By Corollary~\ref{cor:progress}, 
$\mathcal{S}$ is guaranteed to be small, but it is not guaranteed to be inclusion-wise minimal.
By Lemma~\ref{lem:no-later-x-covers-two} and Lemma~\ref{lem:middle-cannot-cover-both}, each point guard on the source segment selected by the slicing process contributes a unique portion of the target that no other guard can see. 

\begin{lemma}
\label{lem:no-later-x-covers-two}
Let $x_i$ and $x_{i+1}$ be two consecutive points produced by the slicing
algorithm on the source segment $\seg{xy}$.  
Then there is \textit{no} point $p$ on the entire source segment $\seg{xy}$
whose visible interval $I(p)$ contains all of the target portions seen by
both $x_i$ and $x_{i+1}$.  
In other words, no point $p$ satisfies
$
I(x_i)\cup I(x_{i+1}) \subseteq I(p)
$.
\end{lemma}

\begin{proof}
We use the following three structural facts established by the slicing algorithm.

\noindent\textbf{(1) Every point between $x_i$ and $x_{i+1}$ is blocked by $\RBV_{x_i}$.}
Since $x_i$ and $x_{i+1}$ are consecutive slicing points, the reflex vertex $\RBV_{x_i}$ is exactly the blocker at the transition point $t_{x_i}$ on the target, i.e., $\LBV_{t_{x_i}} = \RBV_{x_i}$. For any point $p$ strictly between $x_i$ and $x_{i+1}$, the same vertex $\RBV_{x_i}$ blocks $p$'s visibility to the portion of the target before $t_{x_i}$. Hence
$
I(x_i) \not\subseteq I(p)
\quad\text{for every } p \in (x_i, x_{i+1}).
$

\noindent\textbf{(2) No later slicing point $x_{i+2}, x_{i+3},\dots$ can see the region seen by $x_i$.}
Because $\RBV_{x_i}$ determines the transition point $t_{x_i}$ and the slicing algorithm selects $x_{i+1}$ at that exact transition, every later $x$-point $x_{i+k}$ with $k \ge 2$ must lie farther in the direction where $\RBV_{x_i}$ continues blocking. Thus, each such point sees the target only from $t_{x_i}$ onward and therefore cannot see the portion of the target uniquely visible to $x_i$.

\noindent\textbf{(3) No $y$-point except possibly the final meeting point of the $j^{th}$ iteration can see the region seen by $x_i$.}
The $y$-sequence approaches the target from the opposite direction and terminates when it meets the $x$-sequence. All $y$-points except the meeting point $y_j$ stop before reaching the portion of the target uniquely seen by $x_i$. Hence, none of them can see that portion.

From (1)–(3), no point $p$ on the entire source segment can see the entire interval $I(x_i)$. In particular, no such $p$ can simultaneously see the full regions of both $x_i$ and $x_{i+1}$. Therefore, there exists no point $p$ with
$
I(x_i)\cup I(x_{i+1}) \subseteq I(p).
$
This proves the lemma (The same reasoning applies symmetrically to any adjacent pair, so points to the left of $x_i$ are handled by applying the argument to earlier pairs).
\end{proof}

\begin{lemma}
\label{lem:middle-cannot-cover-both}
Let $z$ and $z'$ be two distinct points on the source segment $\seg{xy}$, and let $p$ be any point on $\seg{xy}$ that lies strictly between $z$ and $z'$. Assume that both $z$ and $z'$ have (not necessarily distinct) blocking vertices $\LBV_z,\RBV_z$ and $\LBV_{z'},\RBV_{z'}$, and that their visibility on the target intersects at a point $t_z$ (that is, the intervals $I(z)$ and $I(z')$ overlap at $t_z$).
Then $p$ cannot see the entire visible portions of both $z$ and $z'$ on the target: there is always a nonempty subinterval of $I(z)$ and a nonempty subinterval of $I(z')$ that are invisible from $p$.
\end{lemma}

\begin{proof}
Without loss of generality, assume $z$ lies to the left of $z'$ (otherwise the left and right blocking vertices of $z$ and $z'$ used in the proof would be changed accordingly). The visibility of $z$ on the target is blocked on its right side by $\RBV_z$, producing the right endpoint of $I(z)$, which we denote by $t_z$. Similarly, the visibility of $z'$ is blocked on its left side by $\LBV_{z'}$, producing the left endpoint of $I(z')$; by assumption, the two intervals overlap at $t_z$.

Now consider any point $p$ strictly between $z$ and $z'$ on $\seg{xy}$. Since $p$ lies between them, the blocking vertices $\RBV_z$ and $\LBV_{z'}$ together restrict the visibility of $p$ on the target: the rays $p\LBV_{z'}$ and $p\RBV_z$ define the endpoints of $I(p)$.

Because the endpoints of $I(p)$ are determined by $\LBV_{z'}$ and $\RBV_z$, the interval $I(p)$ is strictly contained between these endpoints of $I(z)$ and $I(z')$. In particular:
\begin{itemize}
  \item $p$ cannot see the part of $I(z)$ that lies beyond the endpoint defined by $\RBV_z$ (that is, the portion of $I(z)$ cut off by $\RBV_z$ before $t_z$),
  \item and $p$ cannot see the part of $I(z')$ that lies beyond the endpoint defined by $\LBV_{z'}$ (that is, the portion of $I(z')$ cut off after $t_z$).
\end{itemize}
Thus $I(p)$ misses at least a small portion of $I(z)$ and at least a small portion of $I(z')$. 
The claim follows.
\end{proof}

Now, we prove the optimality of the slicing algorithm.

\begin{lemma}[Dominance]
\label{lem:dominance}
Suppose no single point sees all of $\seg{uv}$. Let $p,q$ lie on
$\seg{x_0y_0}$ with $q$ not farther from $y_0$ than $p$, and let
$t,w\in\seg{uv}$ with $w$ not farther from $u$ than $t$. If $p$ sees $w$
and $q$ sees $t$, then $q$ sees $w$.
\end{lemma}
\begin{proof}
If $p=q$ or $t=w$, this is immediate. Otherwise, the sides of the convex
quadrilateral $pqtw$ lie in $\P$. Since $\P$ is simple, it contains the
diagonal $\seg{qw}$.
\end{proof}

\begin{theorem}[Minimality]
\label{thm:minimality}
Under Assumption~\ref{assumme:AR}, the slicing algorithm can be used to return a set $\mathcal{S}\subseteq\seg{xy}$ of minimum cardinality among all subsets of $\seg{xy}$ whose visibility polygons cover the target segment $\seg{uv}$.
\end{theorem}

\begin{proof}
Let $\mathcal{S}$ be the set of points produced by the slicing algorithm. It consists of two sequences:
$\mathcal{S}=\{x_0,x_1,\dots,x_k\}\;\cup\; \{y_0,y_1,\dots,y_\ell\}$,
where the $x$-sequence advances from the endpoint $v$ of the target towards $u$, and the $y$-sequence advances symmetrically from $u$ towards $v$.

Let $\mathcal{S}^\star$ be an arbitrary optimal solution, i.e., a minimum-cardinality set of points on $\seg{xy}$ such that
$\seg{uv}\subseteq \bigcup_{s\in\mathcal{S}^\star}\VP(s)$.
We show that $\mathcal{S}^\star$ can be transformed, without increasing its cardinality and without losing coverage, into a set that contains all points produced by the slicing algorithm (except possibly one point arising at the final meeting of the two fronts (in the $j^{th}$ iteration)). This implies $|\mathcal S|\le|\mathcal S^\star|$, and hence optimality.

\noindent\textbf{Initialization (forcing $x_0$ and $y_0$).}
Recall that the algorithm is initialized as follows ($\bigstar$):
\begin{itemize}
\item $x_0$ is the intersection of the source segment $\seg{xy}$ with the line passing through $\overline{v\,\LBV_v}$.
\item $y_0$ is the intersection of $\seg{xy}$ with the line passing through $\overline{u\,\RBV_u}$.
\end{itemize}
This means that by construction, every source point between the endpoint $x$ and $x_0$ can see $v$, while every source point strictly beyond $x_0$ towards $y$ has its visibility towards $v$ blocked (at least) by $\LBV_v$. The analogous property holds symmetrically for $y_0$ and $u$.

Since $\mathcal{S}^\star$ covers the entire target, it must cover the endpoint $v$. Therefore, there exists at least one guard $p^\star\in\mathcal{S}^\star$ such that $v\in I(p^\star)$. By construction of $x_0$, it is the unique extremal source point after which visibility of $v$ becomes blocked by $\LBV_v$. Replacing $p^\star$ by $x_0$ preserves coverage of $v$ and does not reduce coverage elsewhere on the target. Indeed, let $p^\star\neq x_0$ see $w\neq v$. The points $p^\star$ and $v$
lie on opposite sides of the line through $x_0$ and $w$. The triangles
$p^\star x_0w$ and $vx_0w$ share only $\seg{x_0w}$, and the boundary of
their union lies in $\P$. Hence $x_0$ sees $w$. Hence we may assume, without loss of generality, that $x_0\in\mathcal{S}^\star$. A symmetric argument shows that we may also assume $y_0\in\mathcal{S}^\star$.

\noindent\textbf{Inductive exchange invariant.}
We construct from $\mathcal{S}^\star$ a sequence of sets $\mathcal{S}^\star_0,\mathcal S^\star_1,\dots$ such that for each $i\ge 0$:
\begin{itemize}
\item $|\mathcal{S}^\star_i|=|\mathcal{S}^\star|$,
\item $\mathcal{S}^\star_i$ covers $\seg{uv}$,
\item $\{x_0,x_1,\dots,x_i\}\subseteq \mathcal{S}^\star_i$.
\end{itemize}
Initially, $\mathcal{S}^\star_0=\mathcal{S}^\star$ after forcing $x_0$ and $y_0$ (note that there could be situations where $x_{0}=y_{0}$).

\noindent\textbf{Inductive step for the $x$-sequence.}
Recall that for any source point $q$, let $I(q) := \VP(q)\cap \seg{uv}$ denote the visible interval of $q$ on the target. Assume $\mathcal{S}^\star_i$ has been constructed for some $i\ge 0$. Let
$C_i := \bigcup_{r\in\{x_0,\dots,x_i\}} I(r)$
be the portion of the target covered by the enforced $x$-points, and let
$\tau_i$ be the farthest point of $C_i$ when moving along $\seg{uv}$
from $v$ towards $u$. By definition of the slicing algorithm, $\tau_i$ coincides with the transition point $t_{x_i}$.

Since $\mathcal{S}^\star_i$ covers $\seg{uv}$, there exists at least one guard $p^\star\in\mathcal S^\star_i$ such that $\tau_i\in I(p^\star)$. The slicing algorithm constructs $x_{i+1}$ by intersecting the source segment with the line through $\overline{\tau_i\,\LBV_{\tau_i}}$. This construction guarantees that among all source points whose visible interval contains $\tau_i$, the interval $I(x_{i+1})$ extends farthest along the target beyond $\tau_i$.


Since $x_{i+1}$ is the extreme point seeing $\tau_i$, $p^\star$ does not
lie beyond it. Hence, by Lemma~\ref{lem:dominance},
$I(p^\star)\cap[\tau_i,u]\subseteq I(x_{i+1})\cap[\tau_i,u]$.

Thus, replacing $p^\star$ by $x_{i+1}$ preserves coverage of the target and does not increase the number of guards. Define
$\mathcal{S}^\star_{i+1} := (\mathcal{S}^\star_i\setminus\{p^\star\})\cup\{x_{i+1}\}$.
Then $\mathcal{S}^\star_{i+1}$ satisfies the inductive invariant.

By induction, all points of the $x$-sequence produced by the slicing algorithm are forced to appear in any optimal solution.

\noindent\textbf{The $y$-sequence.}
An entirely symmetric argument applies to the sequence $y_0,y_1,\dots,y_\ell$, using the frontier points from the $u$-side and the corresponding right blocking vertices. Hence all $y$-points are also forced.

It remains to consider the two final points. Let $c$ and $d$ be the ends
of the parts of $\seg{uv}$ covered by the earlier $x$- and $y$-points,
and suppose a gap remains between them. If one point $p$ covers this
gap, then $p$ sees $c$. Since the final $x$-point is extreme among the
points seeing $c$, it also covers the gap by Lemma~\ref{lem:dominance}.
Hence it suffices to test whether one of the two final points can be
removed. This takes constant time. If one of them can be removed, we remove it; otherwise both are needed.
Hence $|\mathcal S|\le|\mathcal S^\star|$.
\end{proof}


\section{Necessity of the assumption}
\label{sec:necce}

In this section, we show that there exist simple polygons in which the size of any guard set placed on the source segment must grow proportionally to $\DR$. Consequently, when $\DR$ is superpolynomial in the polygon complexity, no polynomial-size guard set exists on the source segment.

\begin{theorem}[Necessity of Bounded Diameter Ratio]
\label{thm:necessity-ar}
For any arbitrarily large value $M$, there exists a simple polygon $\P$ with complexity $n$, a source segment $\overline{xy}$, and a target segment $\overline{uv}$, such that:
\begin{enumerate}
\item the bounded diameter ratio satisfies $\DR(\P) \ge M$;
\item the target segment is weakly visible from the source segment; and
\item any guard set $S \subset \overline{xy}$ whose visibility polygons cover $\overline{uv}$ satisfies $|S| = \Omega(\DR(\P))$.
\end{enumerate}
\end{theorem}

\begin{figure}[t]
\centering
\begin{tikzpicture}[
    x=2cm,
    y=2cm,
    font=\footnotesize,
    line cap=round,
    line join=round
]

\def\eps{0.2}

\coordinate (x) at (-1,-1);
\coordinate (y) at (-1,1);

\coordinate (u) at (1,-1);
\coordinate (v) at (1,1);

\coordinate (rL) at (0,\eps);
\coordinate (rR) at (0,-\eps);

\coordinate (p) at (-1,0);

\coordinate (a) at (1,{2*\eps});
\coordinate (b) at (1,{-2*\eps});

\fill[gray!8]
(x) -- (y) -- (rL) -- (v) --
(u) -- (rR) -- cycle;

\fill[teal!15]
(p) -- (a) -- (b) -- cycle;

\draw[thick]
(x) -- (y) -- (rL) -- (v) --
(u) -- (rR) -- cycle;

\draw[line width=1.2pt] (x) -- (y);

\draw[line width=1.2pt] (u) -- (v);

\draw[dashed,semithick] (p) -- (a);
\draw[dashed,semithick] (p) -- (b);

\draw[teal!70!black,line width=2.5pt]
(a) -- (b);

\draw[<->,semithick,shorten <=1pt,shorten >=1pt]
(rR) -- (rL)
node[midway,right=2pt] {$2\varepsilon$};

\draw[thin] (1.05,1) -- (1.35,1);
\draw[thin] (1.05,-1) -- (1.35,-1);

\draw[<->,semithick]
(1.3,-1) -- (1.3,1)
node[midway,right=3pt] {$\Theta(\OD)$};

\node[left] at (x) {$x$};
\node[left] at (y) {$y$};
\node[below right] at (u) {$u$};
\node[above right] at (v) {$v$};

\fill (rL) circle (1.8pt);
\fill (rR) circle (1.8pt);

\node[above=4mm] at (rL) {$r_L$};
\node[below=4mm] at (rR) {$r_R$};

\fill (p) circle (1.8pt);
\node[left] at (p) {$p$};

\fill[teal!70!black] (a) circle (1.6pt);
\fill[teal!70!black] (b) circle (1.6pt);

\node[right=2pt,teal!70!black] at (1,0) {$I_p$};

\end{tikzpicture}

\caption{A corridor-shaped simple polygon with two
reflex vertices $r_L$ and $r_R$ separated by distance
$2\varepsilon=\Theta(\ID)$. The source $\seg{xy}$
and the target $\seg{uv}$ have length $\Theta(\OD)$.
The dashed lines illustrate the limiting sightlines
from the midpoint $p$ of the source through the two
reflex vertices. The highlighted visible interval
$I_p$ has length $4\varepsilon=\Theta(\ID)$.
For every guard position on the source, the visible
interval has length at most $4\varepsilon$.}
\label{fig:necessity-ar}
\end{figure}
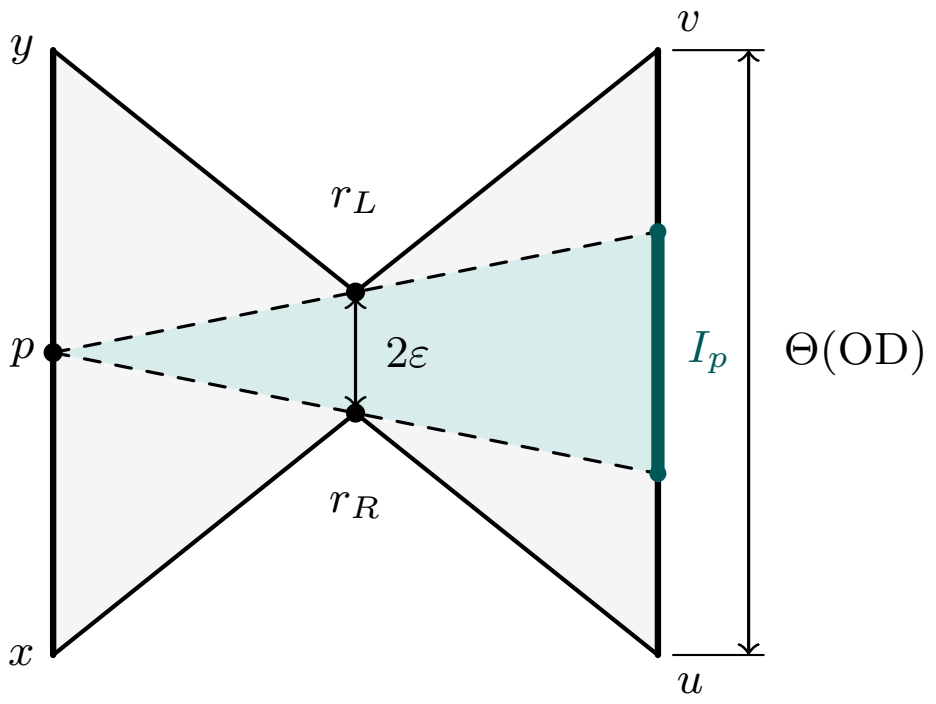

\begin{proof}
Although there may exist families of simple polygons in which the blocking structure along the source segment involves multiple left- and right-blocking reflex vertices, it suffices for our lower-bound construction to consider a much simpler setting. A family of simple polygons can be constructed such as the one we construct in the following.

Fix $0<\varepsilon<1/2$ sufficiently small such that
$\sqrt{2}/\varepsilon\geq M$.

We construct a corridor-shaped simple polygon $\P$ with
exactly two reflex vertices, one on each side of the
corridor, a source segment $\seg{xy}$, and a target
segment $\seg{uv}$ of length $\Theta(\OD)$.
More precisely, consider the simple polygon
$
\P=\{(\xi,\eta):-1\leq\xi\leq1,\quad
|\eta|\leq\varepsilon+(1-\varepsilon)|\xi|\}.
$

Let $\seg{xy}$ and $\seg{uv}$ be the two vertical sides
of $\P$ at $\xi=-1$ and $\xi=1$, respectively.
The boundary consists of two $x$-monotone chains
connecting the source to the target, with two reflex
vertices $r_L=(0,\varepsilon)$ and
$r_R=(0,-\varepsilon)$, as illustrated in
Figure~\ref{fig:necessity-ar}.

By construction, the polygon is simple.
Consider an arbitrary point $p=(-1,s)$ on the source
and a point $(1,t)$ on the target.

The segment joining these two points intersects the
line $\xi=0$ at height $(s+t)/2$. Since both halves
of $\P$ are convex, the two points are visible to
each other if and only if
$
|s+t|\leq2\varepsilon.
$

For every $t\in[-1,1]$, choosing $s=-t$ satisfies
this inequality, and conversely. Hence, the target
and the source are weakly visible from each other.

Consequently, the visible interval
$I_p:=\VP(p)\cap\seg{uv}$ corresponds to the interval
$
[-s-2\varepsilon,-s+2\varepsilon]\cap[-1,1].
$
Therefore, for every $p\in\seg{xy}$, we have
$
|I_p|\leq4\varepsilon.
$

We now establish the relationship between
$\varepsilon$ and $\ID$.

For $s=0$, both blocking reflex vertices exist.
Moreover, since $r_L$ and $r_R$ are the only reflex
vertices of $\P$, every source point admitting two
distinct blocking reflex vertices has the same pair.

Consider two admissible parallel lines passing through
$r_L$ and $r_R$, respectively, with common slope $m$.
Since the edges incident to these reflex vertices
have slopes $\pm(1-\varepsilon)$, the admissibility
conditions of Definition~\ref{def:InnerD} hold precisely
when
$
|m|<1-\varepsilon.
$

Indeed, within this range, the local exterior at
$r_L$ lies strictly above its corresponding line,
while the local exterior at $r_R$ lies strictly
below its corresponding line. Neither line contains
an incident edge, and $\seg{r_Lr_R}\subseteq\P$.

The perpendicular distance between these two
parallel lines is
$
\frac{2\varepsilon}{\sqrt{1+m^2}}.
$

Therefore, by Definition~\ref{def:InnerD},
$
\ID
=\inf_{|m|<1-\varepsilon}
\frac{2\varepsilon}{\sqrt{1+m^2}}
=\frac{2\varepsilon}
{\sqrt{1+(1-\varepsilon)^2}}.
$

Consequently,
$
|I_p|\leq4\varepsilon
\leq2\sqrt{2}\cdot\ID.
$

Furthermore, both weak visibility polygons contain
the source and target segments and lie inside the
square $[-1,1]^2$. Hence, $\OD=2\sqrt{2}$ and
$|\seg{uv}|=2=\Theta(\OD)$.

Thus,
$$
\DR(\P)=\frac{\OD}{\ID}
=\frac{\sqrt{2}\sqrt{1+(1-\varepsilon)^2}}
{\varepsilon}
\geq\frac{\sqrt{2}}{\varepsilon}
\geq M.
$$

Let $\mathcal{S}\subseteq\seg{xy}$ be any guard set
whose visibility polygons cover the entire target
segment $\seg{uv}$.

Since the intervals $\{I_p\mid p\in\mathcal{S}\}$
must collectively cover a segment of length
$\Theta(\OD)$, and each such interval has length
at most $c\cdot\ID$, where $c=2\sqrt{2}$, we obtain
$$
|\mathcal{S}|
\geq\frac{|\seg{uv}|}{c\cdot\ID}
=\frac{\OD}{4\ID}
=\frac{\DR(\P)}{4}
=\Omega(\DR(\P)).
$$
This completes the proof.
\end{proof}

\begin{figure}[htp]
\centering
\includegraphics[scale=0.45]{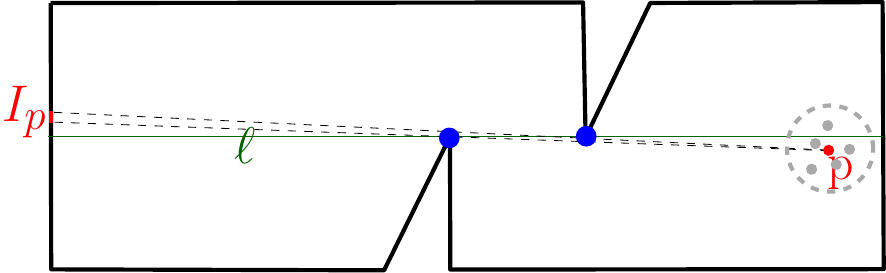}
\caption{A polygon satisfying BM's assumptions but not satisfying a bounded diameter ratio. The line indicated by $\ell$ passes through two reflex vertices.}
\label{fig:bm-vs-ar}
\end{figure}

Figure~\ref{fig:bm-vs-ar} illustrates a polygon satisfying BM's assumptions (general position and integer coordinates) but \textit{not} a bounded diameter ratio: the polygon contains spikes of arbitrarily small width, forcing $\ID$ to zero while keeping $\OD$ bounded. Assumption~\ref{assumme:AR} prevents such pathologies.

 Thus, the bounded diameter ratio is a distinct and complementary structural condition: it is sufficient for finite optimal guarding, and necessary in the sense that without it, no polynomial-size discretization \uline{is guaranteed}. This underscores that bounded $\DR$ captures a geometry-driven regularity that is well-suited to segment visibility problems.

\emph{The preceding results show that the bounded diameter ratio is a geometric parameter through which continuous visibility can be represented by a discrete set of guards. The sufficiency theorem shows that polygons with polynomially bounded $\DR$ admit polynomial-size guard sets, while the necessity theorem shows that this dependence on $\DR$ is asymptotically unavoidable.}

\section{Conclusion}
\label{sec:conclusion}
Visibility is continuous, and in general it admits no finite discretization.  The bounded diameter ratio $\DR$ is a structural condition under which segment visibility can be discretized. Under $\DR=\mathrm{poly}(n)$, the slicing algorithm computes a finite set of guards on a source segment that covers a target segment, and this set can be reduced to a minimum-cardinality one. The dependence on $\DR$ is unavoidable: there are polygons in which every such set has size $\Omega(\DR)$.

An open direction concerns the approximation factor for point
guarding under bounded \(\DR\). King and Kirkpatrick obtained an
\(O(\log\log \OPT)\)-approximation for guarding simple polygons from the
perimeter~\cite{cite:k}.

\bibliography{lipics-v2021-sample-article}

\appendix
\newpage

\section{Proofs related to Section~\ref{sec:contribution}}
\label{sec:proofs}

\begin{observation}
\label{obs:lbvrbvunique}
Given a segment $\overline{xy}$ as the source and a target segment $\seg{uv}$ that is weakly visible to $\overline{xy}$, consider a midpoint on the source, denoted as $q$. There exists a unique reflex vertex obstructing the visibility of $q$, denoted by $\LBV_{q}$. This vertex is unique for $q$. Specifically, if we stand on $\overline{xy}$ with $x$ to our left, $\LBV$ blocks the visibility of $q$ from the left side (if it exists). Similarly, $\RBV$ is unique (if it exists) and blocks the visibility of $q$ from the right side of $\overline{xy}$.
\end{observation}
\begin{proof}
We must show that, for a fixed point $q\in\seg{xy}$, the left- and right-blocking reflex vertices $\LBV_q$ and $\RBV_q$ (when they exist) are each unique. Assume the conditions of the lemma ensure that both exist.

Note that the intersection of a given segment and a given visibility polygon inside a simple polygon is a connected segment (see Lemma~\ref{lem:connected-segment-visibility}). So, $q$ sees a connected segment on the target.

We argue first for the left side; the right side is symmetric. Suppose, toward a contradiction, that $\LBV_q$ is not unique. Then there exists a second reflex vertex $lrv \neq \LBV_q$ which could also obstruct the visibility of $q$ to some portion of the target from the left (see Figure~\ref{fig:lbvrbv}).

\begin{figure}[htp]
\begin{center}
\includegraphics[scale=0.34]{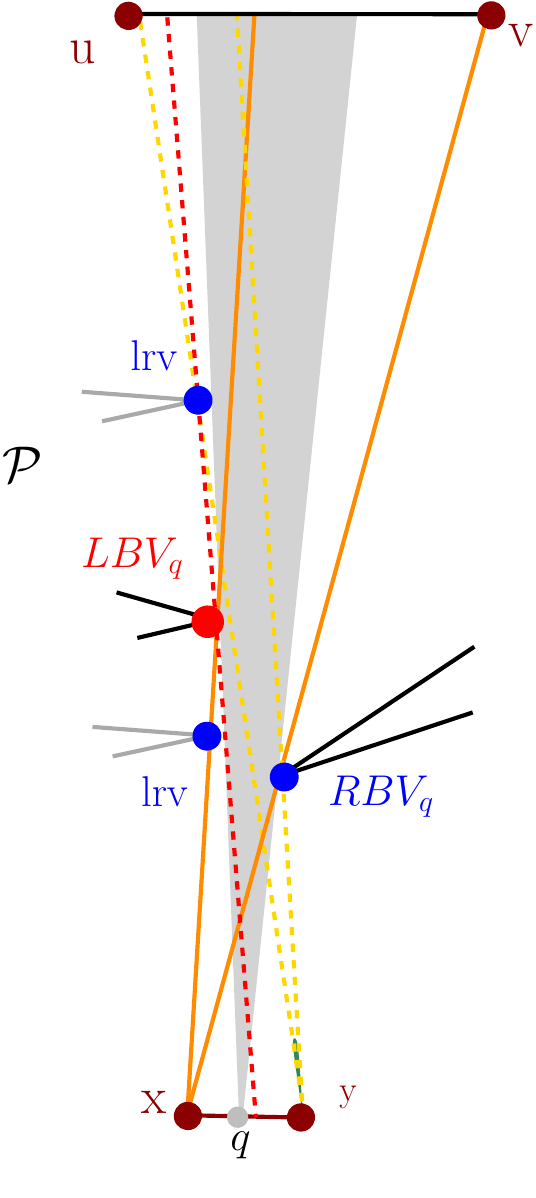}
\caption{Considering a source and a target and a point $q$ on $\seg{xy}$, $\LBV_{q}$ and $\RBV_{q}$ vertices (if they exist) are unique.}
\label{fig:lbvrbv}
\end{center}
\end{figure}

We now justify that no reflex vertex other than $\LBV_q$ can block $q$ on the left. Assume, for contradiction, that such a $lrv$ lies to the left of the segment $\overline{q\,\LBV_q}$ and indeed blocks $q$ from seeing a part of the target. Consider the line $\overline{q\,lrv}$. For $lrv$ to be a valid left blocker distinct from $\LBV_q$, the line $\overline{q\,lrv}$ must place $\LBV_q$ on its left side; otherwise the configuration of $q$ and $lrv$ satisfies the defining property of $\LBV_q$, which would force $lrv$ itself to be $\LBV_q$, a contradiction. Therefore, any putative $lrv\neq\LBV_q$ fails to satisfy the defining left-blocking condition without contradicting the definition of $\LBV_q$. Hence $\LBV_q$ is unique.

The same reasoning, applied to the right side of $q$ and using the symmetric role of the right-blocking vertex, shows that $\RBV_q$ is unique (when it exists).
\end{proof}

\begin{lemma}
\label{lem:connected-segment-visibility}
In a simple polygon $\P$, given a segment $\seg{ab} \in \P$ and a point $p \in \P$, the intersection of $\seg{ab}$ and $\VP(p)$ is a connected segment.
\end{lemma}
\begin{proof}
On the contrary, suppose that the intersection of $\seg{ab}$ and $\VP(p)$ consists of more than one segment. Even if it contains exactly two connected components, this would imply that some portion of $\P$ blocks the visibility of $p$ in between them. In particular, a visible part of $\seg{ab}$ would be followed by an invisible part, and then again by a visible part. Since $\P$ is simple, any blocking portion must be connected to the boundary on the side facing $p$ and lying between $p$ and $\seg{ab}$. Consequently, $\seg{ab}$ would have to intersect the exterior of $\P$, contradicting the assumption that $\seg{ab}$ lies entirely inside $\P$. See Figure~\ref{fig:ab-connectivity}.

\begin{figure}[htp]
\begin{center}
\includegraphics[scale=0.4]{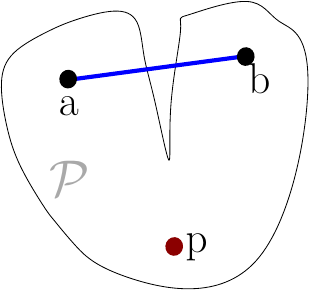}
\caption{The intersection of a segment and a visibility polygon inside a simple polygon is a connected segment.}
\label{fig:ab-connectivity}
\end{center}
\end{figure}
\end{proof}

\begin{lemma}
\label{lem:covering-target}
Given two weakly visible segments, $\seg{xy}$ (the source) and $\seg{uv}$ (the target), inside a simple polygon $\P$, the slicing algorithm described in Subsection~\ref{subsec:slicing-algorithm} generates a set of points on $\seg{xy}$, denoted by $\mathcal{S}$, that collectively \textit{cover} the entire target.
\end{lemma}
\begin{proof}
Without loss of generality, consider $x_i$. Any point $x_i$ sees the target between two lines: one crossing $\seg{x_i\LBV_{x_i}}$ and the other crossing $\seg{x_i\RBV_{x_i}}$. Note that the target is weakly visible to the source. Thus, $ x_0$ (as defined in line $\star$) must see $v$, and the visibility of the $x$ points progressively aims to cover the target in the direction from $v$ to $u$. The reflex vertices that block the visibility of the $x$-labeled points from seeing a part of the target are the $\LBV$ vertices. In each iteration $i$, the line crossing $\seg{x_i\LBV_{x_i}}$ determines $t_{x_{i}}$ (see Figure~\ref{fig:target-sequence} (a)), and $x_{i}$ can see the target starting from $t_{x_{i}}$ (Figure~\ref{fig:target-sequence} (b)). Therefore, the visibility of the $x_i$ points on the target is connected. Thus, the target is visible to $x_i$ from $t_{x_i}$ to $t_{x_{i+1}}$. This process continues until the iteration stops, either when (for an $i$) $x_i$ sees $u$ or when reaching a point $y_i$, where the remaining portion of the target has already been covered by $y$ points from the other side iterations.

\begin{figure}[htp]
\begin{center}
\includegraphics[scale=0.28]{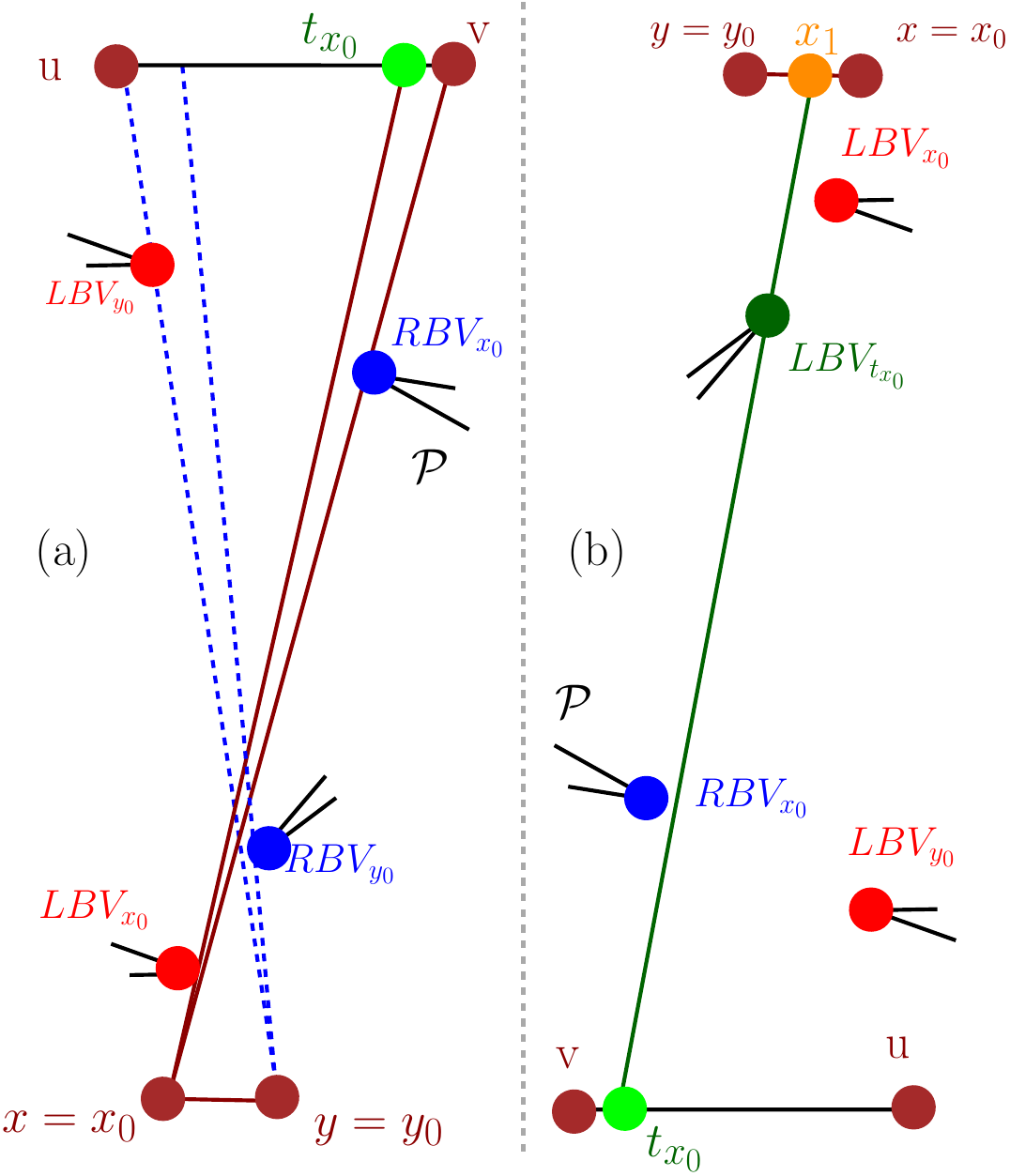}
\caption{The first iteration of the slicing algorithm.}
\label{fig:target-sequence}
\end{center}
\end{figure}
\end{proof}

\begin{lemma}
\label{lem:finite-poly}
The output of the slicing algorithm (as detailed in Subsection~\ref{subsec:slicing-algorithm}) produces a finite set of points, $\mathcal{S}$, on the source. Under Assumption~\ref{assumme:AR}, the size of $\mathcal{S}$ is \textit{polynomial} in $n$, where $n$ represents the complexity of $\P$.
\end{lemma}
\begin{proof}
Without loss of generality, we present the proof considering only the points labeled $x$.

First, observe that $\RBV_{x_{i+1}}$ and $\LBV_{t_{x_i}}$ must be the same reflex vertex. If they were different, $x_{i+1}$ would be able to see a point closer to $v$ on the target, and $\LBV_{t_{x_i}}$ would not be obstructing its visibility.

Thus, in each iteration, $x_i$ sees the target between two lines: one crossing $\seg{x_i\LBV_{x_i}}$ and the other crossing $\seg{x_i\RBV_{x_i}}$. And, the visibility intervals of $x$ points are connected, and each covers a part larger than $\ID$ (from Observation~\ref{obs:I-larger-ID}). We know that the number of points on the source obtained by the slicing algorithm is upper bounded by the ratio of $\OD$ to $\ID$.
\end{proof}

\begin{lemma}
\label{lem:j-iteration}
Given two weakly visible segments, the source $\seg{xy}$ and the target $\seg{uv}$, inside a simple polygon $\P$, the slicing algorithm presented in Subsection~\ref{subsec:slicing-algorithm} completes its execution in the $j^{th}$ iteration, where $y_j$ lies to the left of (or on) $x_j$. In this iteration, the target segment is guaranteed to be fully covered.
\end{lemma}
\begin{proof}
We only have to prove that $t_{y_{j}}$ lies to the left of (or on) $t_{x_{i}}$. This means that the coverage of the target from the left meets the coverage from the right side.

Without loss of generality, suppose the visibility of both $x_j$ and $y_j$ is obstructed by reflex vertices. Consider the triangle formed by the points $x_j$, $y_j$, and $\LBV_{x_j}$. Since $y_j$ is to the left of $x_j$ and has visibility of some part of the target, $y_j$ must lie to the left of the line passing through $\seg{x_j\LBV_{x_j}}$. Similarly, analyzing the triangle formed by $x_j$, $y_j$, and $\RBV_{y_j}$ reveals that $x_j$ lies to the right of the line passing through $\seg{y_j\RBV_{y_j}}$. Given that $\LBV_{x_j}$ lies to the left of the interior of $\P$ and $\RBV_{y_j}$ lies to the right of the interior of $\P$, the lines passing through $\seg{x_j\LBV_{x_j}}$ and $\seg{y_j\RBV_{y_j}}$ must intersect, imaging their intersection on the target. Consequently, $t_{x_j}$ lies to the left of $t_{y_i}$ on the target.

\begin{figure}[htp]
\begin{center}
\includegraphics[scale=0.22]{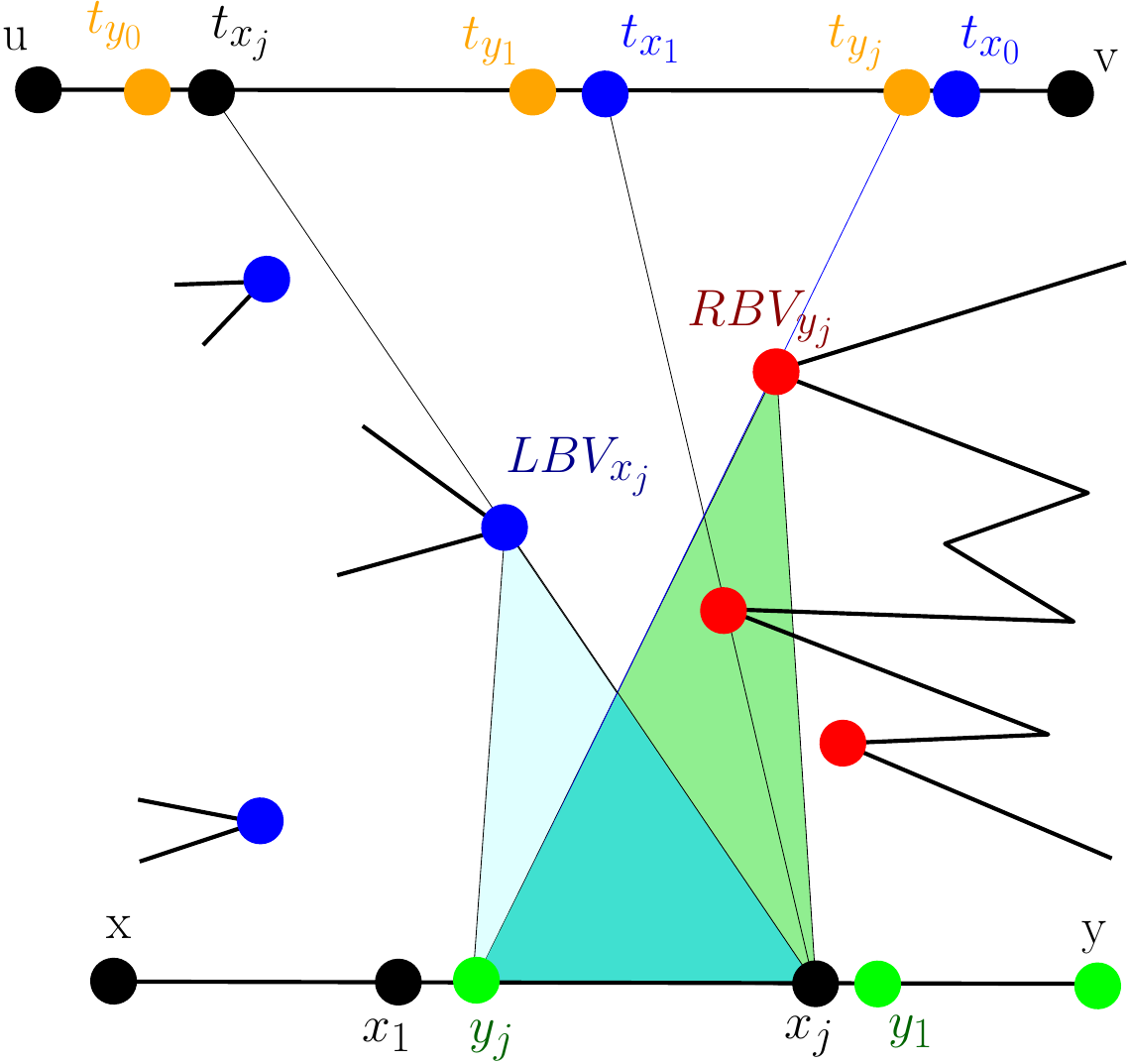}
\caption{In this example, $j=2$. It demonstrates the $j^{th}$ iteration, where $y_j$ is positioned to the left of $x_j$.}
\label{fig:j-iteration-coverage}
\end{center}
\end{figure}

In case $x_j$ and $y_j$ coincide at a single point, the $\LBV$ and $\RBV$ of that point are distinct. The lines passing through $x_j$ (or $y_j$) and $\LBV$, and through $x_j$ (or $y_j$) and $\RBV$, intersect the target at different points, so again $t_{x_j}$ lies to the left of $t_{y_j}$.
\end{proof}

\end{document}